\documentclass[sigconf, nonacm]{acmart}
\usepackage{pvldb}
\usepackage{tabularx}
\usepackage{booktabs}
\usepackage{array}
\usepackage{float}
\usepackage{algorithm}       
\usepackage{algpseudocode}   
\usepackage{float}
\usepackage{amsmath}
\usepackage[most]{tcolorbox}
\usepackage{makecell}
\usepackage[nameinlink]{cleveref}
\usepackage{todonotes}

\newcolumntype{Y}{>{\raggedright\arraybackslash}X}

\usepackage{tabularx,booktabs,array,ragged2e}
\newcolumntype{L}{>{\RaggedRight\ttfamily\small\arraybackslash}X}

\newcommand{\parhead}[1]{\noindent\textbf{#1}}

\renewcommand\vldbdoi{XX.XX/XXX.XX}
\renewcommand\vldbpages{XXX-XXX}
\renewcommand\vldbavailabilityurl{URL_TO_YOUR_ARTIFACTS}

\begin{document}
\title{ReGenSQL: A Hybrid Query Rewrite Framework with Genetic Improvement and Large Language Models}

\author{Hassan Kandil}
\orcid{0009-0007-1283-4028}
\affiliation{%
  \institution{University College London}
  \city{London}
  \country{United Kingdom}
}

\author{Carol Hanna}
\orcid{0009-0009-7386-1622}
\affiliation{%
  \institution{University of Edinburgh}
  \city{Edinburgh}
  \country{United Kingdom}
}

\author{Justyna Petke}
\orcid{0000-0002-7833-6044}
\affiliation{%
  \institution{University College London}
  \city{London}
  \country{United Kingdom}
}

\begin{abstract}
Optimising SQL query execution remains a core challenge in relational database systems, as semantically equivalent queries can differ in runtime by several orders of magnitude. Traditional optimisers often misestimate costs and fail to explore the full transformation space, while recent Large Language Model (LLM)–based approaches generate promising rewrites but typically settle on a single candidate without systematic search. This work presents \textbf{ReGenSQL}, a hybrid framework that integrates Genetic Improvement (GI) with retrieval-augmented LLM guidance to explore query rewrites more effectively. ReGenSQL leverages Apache Calcite’s verified transformation rules to ensure semantic correctness, uses R-Bot to seed diverse LLM-informed candidates, and applies evolutionary search to refine rewrites under fitness functions based on either estimated or actual execution cost.
Evaluation on the TPC-H benchmark demonstrates that ReGenSQL achieves a clear trade-off between efficiency and effectiveness. 
In effectiveness-focused settings, the LLM+GI variant with execution latency fitness reduces execution time by 50.5\% on average, with 39.7\% median and 91.0\% 75th-percentile latency, surpassing state-of-the-art systems in both query coverage and number of improvements.
In efficiency-focused settings, the GI-only configuration attains a mean rewrite latency of just 5s, nearly 36$\times$ faster than the baseline, while still delivering competitive performance gains without the computational and monetary overhead of LLMs.
Evaluations on DSB and JOB further demonstrate transfer beyond TPC-H, with ReGenSQL improving up to 50.0\% and 23.0\% of queries, respectively, versus 13.16\% and 3.54\% for the baseline.
Overall, our findings demonstrate that GI alone is a strong optimisation strategy and that LLM guidance provides situational benefits, making ReGenSQL a robust and adaptable approach to SQL query rewriting.

\end{abstract}

\maketitle

\section{Introduction}

SQL (Structured Query Language) is widely used for expressing data retrieval and transformation tasks across domains such as analytics, finance, scientific computing, and web applications. It remains the foundational language for relational data handling in analytics workflows \cite{bhardwajSQLEmpoweringData}, and is employed by auditors in finance for precise data retrieval \cite{SQLFinance}. Additionally, SQL integrates with tools like Python to facilitate real‑time data processing in scientific and enterprise environments \cite{shahrokhi2024pytondefficientpythondata}, and it enables real-time stream processing for web and enterprise systems \cite{begoliOneSQLRule2019}. 

Optimising the execution performance of SQL queries remains a fundamental challenge in relational database systems. While SQL’s declarative nature allows users to specify \textit{what} results they want without prescribing \textit{how} to compute them, execution efficiency can vary dramatically depending on the formulation of the query. Two semantically equivalent queries can differ in runtime by several orders of magnitude: for example, in the Join Order Benchmark (JOB), different join orders for the same query can lead in some cases to performance differences of more than four orders of magnitude \cite{leis2015good}. Poorly optimised queries with inefficient join ordering, redundant subqueries, or unpushed predicates thus severely inflate execution costs and hinder scalability.

Query optimisation can be performed at two levels. Logical optimisation (query rewriting) transforms a query into a semantically equivalent but potentially cheaper form, for example, by pushing down predicates, flattening subqueries, or reordering joins \cite{apacheCalcite}. Physical optimisation (plan selection) instead searches the plan space, deciding on join algorithms, index use, or parallel execution strategies \cite{raval2015joinorder}. While both levels are important, traditional optimisers such as the System~R \cite{astrahan1976systemr} architecture focus heavily on plan-level decisions. They rely on cardinality estimates and cost models that are often inaccurate, sometimes by factors of 10$\times$--1000$\times$ \cite{leis2015good}, leading to poor execution plans. Moreover, the search space is deliberately limited for tractability, leaving many promising rewrites unexplored. As a result, these systems frequently miss opportunities to improve performance by altering the query text itself.

Several alternative paradigms have been explored. Genetic Improvement (GI) applies evolutionary algorithms to query optimisation by encoding join orders or operator trees as chromosomes and evolving them towards lower costs \cite{geneticSLR,chande2019GAQO,raval2015joinorder}. While effective for plan-level search, GI is largely restricted to SPJ queries and struggles with correlated subqueries, aggregations, and window functions. More recently, large language models (LLMs) have been applied to query rewriting. Systems such as R-Bot \cite{rbot}, LLM-R\(^2\) \cite{llmr2}, GenRewrite \cite{genrewrite}, LITHE \cite{lithe}, and QUITE \cite{quite} use prompt-based or retrieval-augmented generation to produce high-level SQL rewrites. These systems leverage rewrite rules encoded in natural or formal language and validate rewrites using techniques ranging from pattern application to counterexample-guided refinement. These approaches show strong potential: they can capture rich semantic patterns, generalise beyond handcrafted rules, and handle complex constructs such as nested queries and aggregations. However, most LLM-based systems rely on single-shot inference and do not explore the transformation space beyond the initial prediction, resulting in missed optimisation opportunities and higher susceptibility to invalid or suboptimal rewrites.

This paper introduces \textbf{ReGenSQL}, a hybrid framework that combines genetic improvement (GI) with large language model (LLM)-based rewriting to enhance SQL query performance. The framework leverages formal transformation rules from Apache Calcite \cite{apacheCalcite} to ensure semantic correctness and incorporates the R-Bot retrieval-augmented generation (RAG) system \cite{rbot} to optionally seed the initial population with LLM-informed candidates. A genetic algorithm then evolves this population through mutation and selection, guided by a fitness function based on estimated or actual execution cost. Our results show that ReGenSQL strikes a balance between effectiveness and efficiency. When effectiveness is prioritised, its LLM+GI configuration with execution latency fitness (ELF) achieves execution latency reductions of 50.5\%, 39.7\%, and 91.0\% for the mean, median, and 75th percentile on TPC-H, outperforming the state-of-the-art, especially in query coverage and the number of queries improved. On the other hand, when efficiency is the main goal, the GI-only configuration achieves a mean rewrite latency of just 5s, nearly 36$\times$ faster than the state-of-the-art tool and without the high computational and monetary cost of LLMs, while still delivering competitive performance improvements.
Evaluations on DSB and JOB further show that these benefits extend beyond TPC-H, with ReGenSQL improving substantially more queries than R-Bot on both benchmarks. 
This demonstrates that traditional techniques such as GI alone can remain highly effective in many applications. To our knowledge, this is the first framework that systematically integrates RAG-augmented LLM generation with evolutionary search for SQL rewriting.

The main contributions are:
(i) design of a modular framework that integrates RAG-informed LLM generation with evolutionary search, (ii) extension of GI-based optimisation to support complex SQL constructs such as subqueries, aggregations, and CTEs, beyond the SPJ focus of prior GI approaches \cite{geneticSLR,chande2019GAQO}, (iii) an iterative search that starts from a diverse population of candidate query rewrites generated by a retrieval-augmented LLM and refines them across generations, addressing the single-shot limitation of existing LLM-based systems, and (iv) an empirical evaluation on the TPC-H, JOB, and DSB benchmarks, demonstrating improvements over state-of-the-art query rewrite tools.

\section{Background}
\label{sec:background}

In this section, we provide the background necessary to contextualize our work. 
We first outline the fundamentals of SQL query optimisation, contrasting traditional plan-space techniques with query-space rewriting. We then review rule-based approaches that guarantee semantic correctness through algebraic transformations, before discussing Genetic Improvement (GI) methods that apply evolutionary search to query plans but struggle with complex SQL constructs. Finally, we highlight the challenge of preserving query semantic equivalence, contrasting the guarantees of rule-based systems with the flexibility and risks of approaches guided by large language models (LLMs).

\subsection{SQL Query Optimisation}
Relational database management systems (RDBMS) rely on SQL as the standard interface for querying data. While users write high-level declarative queries, the database query optimiser is responsible for selecting an efficient execution plan that satisfies the query’s semantics. Traditional optimisers use a combination of heuristics and cost-based methods to estimate the best plan, focusing on operations such as join ordering, index selection, and predicate pushdown \cite{chaudhuri1998queryoptimization}. However, these methods are constrained by static rule sets and often fail to discover performance-enhancing rewrites that preserve the query's result but differ syntactically.

Query optimisation techniques typically fall into two categories: \textit{plan-space} optimisation and \textit{query-space} rewriting. The former focuses on reordering relational operations without altering the original SQL query, while the latter involves rewriting the SQL itself into semantically equivalent forms that may yield better execution plans when re-parsed by the optimiser. Plan-space methods are well-supported by most RDBMSs \cite{selinger1979access,chaudhuri1998queryoptimization,leis2015good}, but query-space rewriting has seen increasing research attention due to its potential to unlock otherwise unreachable performance improvements \cite{wetune, querybooster, yu2020query, quite, rbot,llmr2}.

\subsection{Rule-based Query Rewrites}
Rule-based query rewriting is one of the most established techniques in relational query optimisation. In this approach, a SQL query is transformed into a semantically equivalent form by applying a set of predefined transformation rules, typically derived from relational algebra equivalences. Systems such as Apache Calcite \cite{apacheCalcite} implement hundreds of these rules and have been widely adopted as core components in modern query optimisers. Common examples include predicate pushdown \cite{graefe1993query}, join reordering \cite{leis2015good}, view expansion \cite{halevy2001answering}, and subquery flattening \cite{galindo2001orthogonal}, all of which enable significant improvements in query execution efficiency without altering query semantics.

\subsection{Genetic Improvement for Query Optimisation}

Genetic Improvement (GI) applies evolutionary algorithms to software artefacts, including SQL query plans, by iteratively modifying and evaluating candidate solutions to improve performance metrics such as execution time or resource cost \cite{petke2018genetic, chande2019GAQO}. In the context of database query optimisation, GI has typically been applied not at the SQL level but at the level of query plans.\cite{geneticSLR}

Past work in this area has primarily focused on optimising join order and other aspects of the relational algebra tree~\cite{optimisingSQLGI,joinOptEvo,queryOptGA2021, mamghani2007gajoinorder}. For example, candidate join orders are represented as chromosomes and evaluated using cost models or execution time \cite{kurniasih2019heuristics}. This approach has been effective in tasks such as join enumeration and relational algebra tree optimisation. However, such methods are often limited to Select-Project-Join (SPJ) queries and assume a fixed logical form for the input query. They typically do not generalise well to complex SQL constructs such as subqueries, common table expressions (CTEs), aggregations, or window functions.

Moreover, most GI-based systems assume that all plan variants are semantically equivalent to the original query by construction, given that they operate within the bounds of a fixed logical algebra. As a result, they rarely incorporate semantic equivalence validation mechanisms. This gap becomes critical when extending GI to more flexible transformation regimes beyond query plans.

\subsection{Semantic Equivalence in Query Optimisation}
A central challenge in query optimisation is ensuring that transformations preserve \emph{semantic equivalence}, meaning that the optimised query must produce the same results as the original under all valid database states. Physical optimisations generally avoid this issue since they operate only at the execution plan level without altering query semantics. Logical optimisations and query rewrites are more susceptible to semantic drift.

Rule-based rewrites address this challenge by relying on formally proven transformation rules. Systems such as Cascades \cite{graefe1995cascades}, Apache Calcite \cite{apacheCalcite}, WeTune \cite{wetune} and QueryBooster \cite{querybooster} guarantee equivalence by applying algebraic identities (e.g., commutativity of joins, predicate pushdown), ensuring that rewritten queries remain semantically identical to the original \cite{querybooster,wetune}. These approaches provide strong guarantees but are limited by the coverage of the rule set. Additionally, in the case of complex queries many rules can be applied, and some might degrade performance or conflict, making it an NP-hard problem to select the optimal rule sequence.

LLM-generated rewrites introduce greater flexibility but also a higher risk of semantic errors due to the probabilistic nature of generation. Mitigation strategies include logical reasoning tools such as the QED solver \cite{qedsolver, lithe}, which can formally verify equivalence, and execution-based validation \cite{lithe}, which compares outputs on full or sampled datasets. While broadly applicable, execution-based methods are computationally expensive and may be vulnerable to sampling bias or data skew.

\section{Approach}
\label{sec:approach}

In this section, we outline our approach and the rationale behind ReGenSQL's design. We begin with a system overview of ReGenSQL, then detail the Genetic Improvement optimiser and its evolutionary search process. We next describe the LLM-guided rule selection mechanism and conclude with the query rewrite execution workflow in Calcite and PostgreSQL.

\begin{figure*}[t] \centering \includegraphics[width=0.5\textwidth]{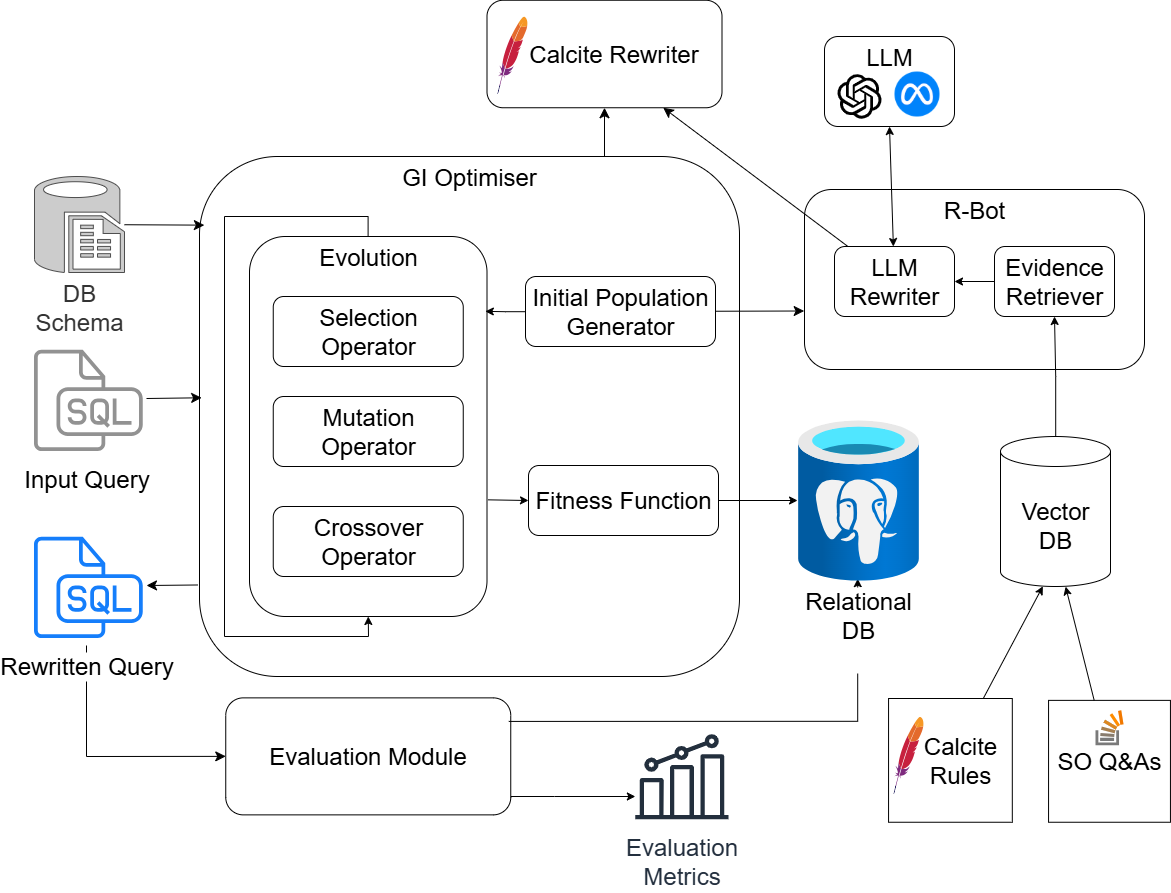} \caption{System architecture of ReGenSQL. Input queries are rewritten using Apache Calcite and a Genetic Improvement optimiser with optional LLM guidance using R-Bot, and PostgreSQL evaluates the variants to select the best-performing query.} \Description{A block diagram showing the ReGenSQL architecture. The input SQL query and schema flow into Apache Calcite’s rewrite engine, which enumerates applicable rules. These rules are processed by a Genetic Improvement optimiser, operating either in GI-only mode or guided by an LLM via R-Bot. The optimiser outputs rewritten queries, which are compared against the original using PostgreSQL cost estimation or actual execution time.} \label{fig:system_architecture} \end{figure*}

\subsection{System Overview}

The proposed system, ReGenSQL, takes as input an SQL query to be optimised along with the database schema definition expressed as \texttt{CREATE TABLE} statements. The schema is essential, as it provides the relational context required to reason about valid query rewrites. \Cref{fig:system_architecture} illustrates the overall architecture of ReGenSQL, showing how the query, schema, and optimisation modules interact to produce rewritten queries.

Apache Calcite’s rewrite engine \cite{apacheCalcite} is first used to identify all transformation rules applicable to the input query. These rules capture equivalence-preserving logical transformations such as join reordering, predicate pushdown, and subquery flattening, which guarantee the semantic correctness of the rewritten query.

The rewrite process is orchestrated by the Genetic Improvement (GI) module, which applies evolutionary search to discover an effective sequence of Calcite rules that yields a rewritten query with lower execution cost. ReGenSQL supports two optimisation modes. In the GI-only mode, the optimiser relies solely on stochastic genetic operators to explore rule sequences. In the LLM-guided mode, the optimiser integrates a retrieval-augmented generation (RAG) engine powered by R-Bot \cite{rbot}, which retrieves relevant query rewrite cases from a curated knowledge base and uses a large language model to propose and prioritise promising rule sequences. In both modes, candidate queries are compared against the original to assess whether the optimisation has led to measurable performance improvements, since equivalence-preserving rewrites do not always guarantee better runtime.

\subsection{Genetic Improvement Optimiser}

The GI optimiser applies a population-based evolutionary algorithm to search for an optimal sequence of rewrite rules. Candidate solutions (chromosomes) are encoded as permutations of applicable Calcite rules for the input query. The optimiser proceeds through the following main components: (1) Initial population generator, (2) Fitness function, (3) Selection operator, (4) Mutation operator, (5) Crossover operator, (6) Evolution loop.


ReGenSQL generates the initial population of rule sequences either by random sampling of the applicable Calcite rules, or (in the LLM-guided mode) by using R-Bot’s RAG engine to propose candidate strategies. This seeding process strikes a balance between unbiased exploration and knowledge-informed search.
The fitness function applies each rule sequence to the input query via Calcite, producing a rewritten query. The quality of a candidate is assessed either by PostgreSQL’s cost model using \texttt{EXPLAIN}, or by measuring actual execution latency with \texttt{EXPLAIN ANALYZE} \cite{postgresqlexplain}. The optimisation objective is the minimisation of query cost or runtime.
Parent solutions are chosen using $k$-tournament selection, where $k$ individuals are sampled at random and the best (lowest-cost) among them is selected. Tournament selection is widely adopted in evolutionary computation due to its balance between selective pressure and population diversity~\cite{goldberg1991comparative}.\looseness=-1

Genetic diversity is introduced by a mutation operator that randomly selects one of three types: \emph{insert}, \emph{replace}, or \emph{delete} \cite{petke2018genetic}. The operator then applies the first valid option based on the current individual’s rule sequence. Specifically, if the mutation type is \emph{insert}, a random rule from the set of applicable Calcite rules is inserted at a random position, provided the sequence length is less than the total number of applicable rules. If the type is \emph{replace}, one existing rule is substituted with another randomly chosen applicable rule, provided the sequence is non-empty. Finally, if the type is \emph{delete}, a randomly chosen rule is removed, provided that the sequence contains more than one rule. This ordering of checks avoids invalid mutations, while allowing the population to explore new and diverse regions of the search space. Such small perturbations prevent premature convergence and enable exploration of novel rule combinations, which has been shown to be effective for program improvement \cite{langdon2015optimisation}.
New offspring are generated via single-point crossover: two parent sequences are split at randomly chosen cut-points and recombined to form two children. This promotes exploitation by combining partial solutions while maintaining diversity, and has proven effective in permutation-based genetic search problems \cite{eiben2003introduction}.\looseness=-1

The evolution loop begins with the initial population, which is evaluated using the fitness function. The best individual is identified (i.e., the one with the minimum fitness value, since the objective is to minimise query cost). At each subsequent generation, the best individual is automatically preserved in the next population through \emph{elitism}, a strategy that guarantees the survival of the current best solution and is known to accelerate convergence without compromising diversity \cite{du2018elitism}. The remainder of the new population is constructed iteratively: two parent individuals are selected using the selection operator, and depending on the crossover probability ($p_c$), the crossover operator is applied to produce two offspring. Mutation is then applied with a fixed probability ($p_m$), either to the offspring or to the parents (if crossover is not performed), ensuring continued exploration of the search space. The resulting individuals are added to the new population until the required population size is reached. The fitness of the new generation is then evaluated, and the global best solution is updated if an improvement is observed. This process is repeated across generations until the predefined maximum number of generations is reached, at which point the best individual found during the search is returned as the final solution. The overall evolutionary search procedure is summarised in \Cref{alg:evolution_loop}.

The result of this evolutionary process is a rewritten query along with the sequence of transformation rules that led to it. This query is then compared against the original to assess whether the optimisation strategy yielded a measurable performance improvement.

Compared to prior genetic improvement approaches \cite{petke2018genetic, geneticSLR, chande2019GAQO}, which have largely focused on join reordering or query plan selection, ReGenSQL differs in both implementation and application. At the implementation level, it represents rule sequences as chromosomes within Calcite’s rewrite framework, enabling systematic exploration of semantically equivalent query forms rather than ad-hoc program edits. It also supports LLM-guided seeding, which introduces knowledge-informed initial populations. At the application level, ReGenSQL extends GI from program improvement to database query optimisation, combining Calcite rewrites with PostgreSQL cost and runtime evaluation to target performance gains on complex SQL queries.

\begin{algorithm}
\small
\caption{Evolutionary Optimisation Loop in ReGenSQL}
\label{alg:evolution_loop}
\begin{algorithmic}[1]
\State Initialise population $P$ with $N$ individuals
\State Evaluate fitness of all individuals in $P$
\State $best \gets$ individual with minimum fitness
\For{$g = 1$ to $max\_generations$}
    \State $P_{new} \gets \{\}$
    \State Add $best$ to $P_{new}$ \Comment{Elitism preserves best solution \cite{du2018elitism}}
    \While{$|P_{new}| < N$}
        \State Select two parents $p_1, p_2$ using tournament selection
        \If{random() $< p_c$} 
            \State Single-point crossover on $p_1, p_2$ to produce $c_1, c_2$
        \Else 
            \State $c_1 \gets p_1$; $c_2 \gets p_2$
        \EndIf
        \For{each child $c \in \{c_1, c_2\}$}
            \If{random() $< p_m$}
                \State Apply mutation (insert, replace, or delete rule)
            \EndIf
            \State Add $c$ to $P_{new}$
        \EndFor
    \EndWhile
    \State Evaluate fitness of all individuals in $P_{new}$
    \State Update $best$ if a new minimum fitness individual is found
    \State $P \gets P_{new}$
\EndFor
\State \Return $best$
\end{algorithmic}
\end{algorithm}

\subsection{LLM-Guided Rule Selection}

In addition to the GI-only optimisation strategy, ReGenSQL incorporates a hybrid approach that leverages large language models to guide the search for effective query rewrites. This integration is realised through R-Bot \cite{rbot}, a retrieval-augmented generation (RAG) framework designed for query optimisation. 

R-Bot operates by retrieving semantically relevant query rewrite cases from a curated knowledge base constructed from community-driven discussions (e.g., StackOverflow). Each case contains natural language explanations of query optimisation strategies, corresponding SQL rewrites, and the Calcite rules applied. Using these retrieved examples as context, the LLM is prompted to (i) summarise candidate rewrite strategies, (ii) select the most relevant Calcite rules from the applicable set, and (iii) propose an effective ordering of these rules. This process transforms free-form retrieval into actionable, semantically safe rule sequences.

The GI optimiser then incorporates these LLM-guided rule sequences into its initial population. By seeding the evolutionary search with rule orders that are informed by prior optimisation knowledge, the hybrid strategy aims to enhance the exploration of the search space. This reduces the likelihood of the optimiser spending generations on unproductive rule combinations. As a result, the LLM-guided mode can provide a balance between informed guidance and evolutionary exploration, complementing the purely stochastic GI-only strategy.

\subsection{Query Rewrite Execution}

ReGenSQL performs query rewriting through the \texttt{CalciteRewriter} module, which provides a Python interface to the Apache Calcite rewriting engine by means of the JPype library. This integration allows Python code to interact directly with Calcite’s Java APIs while preserving the full functionality of Calcite’s rule-based optimiser. 

During the rewrite process, Calcite applies transformation rules to the query’s logical plan. The rules are executed in sequence, where each rule matches a pattern in the relational algebra tree and produces an alternative expression with identical semantics but potentially lower execution cost. The resulting output is a semantically equivalent SQL query that can be executed by PostgreSQL. The use of Calcite ensures that transformations such as predicate pushdown, join reordering, or subquery flattening never alter the correctness of query results, but only influence their performance characteristics.

It is therefore important to note that the choice of which rules to apply, and in what order, affects only the physical performance of the query and not its semantics. Calcite explicitly guarantees this property by ensuring that all optimisation rules are semantics-preserving transformations over relational algebra expressions \cite{apacheCalcite}. This makes it a robust foundation for our genetic improvement framework, where rule sequences are explored and evolved without the risk of semantic drift in query outputs.

\section{Research Questions}
\label{sec:research_questions}

The primary goal of this study is to investigate whether applying Genetic Improvement (GI) to the search for query rewrite rules can enhance the optimisation of SQL query execution, and whether guiding this search process with Large Language Models (LLMs) can yield additional improvements. To address this goal, we frame our work around five guiding research questions. Each question targets a distinct dimension of the problem. RQ1 and RQ2 establish the intrinsic properties of our system by assessing its absolute effectiveness (improvements over unoptimised queries) and efficiency (computational trade-offs in the search process). These questions ensure that ReGenSQL is both beneficial and practical in its own right, independent of external comparisons. In contrast, RQ3 is extrinsic: it situates our method within the broader landscape by benchmarking against state-of-the-art LLM-based techniques. This separation is necessary, as showing competitive performance relative to prior work is only meaningful once the system’s standalone effectiveness and efficiency have been validated. RQ4 isolates the specific contribution of LLM guidance to the GI search process. Finally, RQ5 considers benchmarks with different schemas and query structures to examine whether ReGenSQL generalises and consistently improves query execution performance.

\textbf{RQ1 (Effectiveness): To what extent does the proposed system improve query execution performance compared to unoptimised queries?}

The fundamental aim of query optimisation is to reduce execution time without altering query semantics. This question evaluates whether ReGenSQL achieves measurable performance improvements over baseline (original) queries. By answering this, we establish whether our system is effective at generating query rewrites that provide tangible execution-time benefits in practice.

\textbf{RQ2 (Efficiency): How efficiently can the system explore the query transformation space to identify high-performing rewrites, and what computational trade-offs arise?}  
Although GI and LLMs can improve exploration of the search space, they may also introduce additional computational overhead. This question investigates the balance between optimisation gains and computational cost. It allows us to assess whether the search process converges quickly to good solutions or whether improvements come at the expense of excessive runtime, which is critical for the feasibility of applying the system in real-world settings.

\textbf{RQ3 (Comparative Performance): How does the proposed system perform relative to state-of-the-art stand-alone LLM-based query optimisation techniques in terms of effectiveness and efficiency ?}  
This question positions our system within the state-of-the-art by comparing it against leading LLM-based optimisation techniques. Although LLMs have shown strong results in generating efficient rewrites, their effectiveness and efficiency relative to pure GI and to LLM-guided GI remain unclear. Benchmarking against these baselines shows whether our method achieves greater execution-time gains while keeping resource usage competitive, highlighting trade-offs between purely LLM-driven and the proposed system.

\textbf{RQ4 (LLM Contribution): What is the impact of LLM-guided rule selection on the overall performance and efficiency of the optimiser compared to the GI-only approach?}  
One of the main novel contributions of this work lies in integrating LLM guidance into the GI search process. This question isolates the contribution of the LLM component by directly comparing the hybrid strategy against the GI-only baseline. It helps us understand whether LLM guidance improves the exploration of the transformation space, increasing the likelihood of finding higher-performing rewrites.

\textbf{RQ5 (Generalisability): To what extent do the performance benefits of ReGenSQL generalise across benchmarks with different schemas, workloads, and query characteristics?}
The initial evaluation on establishes ReGenSQL’s effectiveness on analytical decision-support queries, but does not demonstrate whether these benefits transfer to other workloads. RQ5 therefore evaluates ReGenSQL on additional benchmarks, comparing the best-performing GI-only and LLM-guided GI configurations against an LLM-based baseline.

\section{Methodology}

In this section, we present the methodology adopted for this research, outlining the overall design of our study, the rationale behind the chosen approaches, and the steps undertaken to ensure the validity and reliability of our findings.

To address the research questions, we employ multiple measures of performance. Effectiveness is evaluated by comparing the execution times of the original and rewritten queries. For each case, we record whether the rewrite yields an improvement and track the proportion of queries successfully optimised. Efficiency, in contrast, is assessed by measuring the time required to generate a rewritten query as well as the overall end-to-end latency. Together, these measures allow us to capture both the quality of optimisations and the computational costs associated with producing them. 

We first started by conducting preliminary tuning on a subset of queries to optimise the hyperparameters of the GI algorithm, described in detail in Section~\ref{sec:tuning}. This ensures that the evolutionary search is appropriately tailored to the query optimisation problem and improves its performance in producing high-quality rewrites.

To answer \textbf{RQ1} and \textbf{RQ2}, we evaluate both the GI-only optimiser and the LLM-guided GI optimiser on TPC-H queries. For each optimiser, we experiment with two fitness functions: (i) PostgreSQL’s estimated cost and (ii) actual execution time. This enables us to assess both the impact of different optimisation strategies and the trade-offs between approximate and precise fitness evaluations. To address \textbf{RQ3}, we benchmark ReGenSQL against a state-of-the-art LLM-based query rewriting tool, R-Bot \cite{rbot}, and compare its effectiveness and efficiency. For \textbf{RQ4}, we perform a direct comparison between the GI-only and LLM-guided variants of ReGenSQL, analysing trade-offs across performance, efficiency, and convergence metrics to isolate the impact of incorporating LLM guidance. Finally, we demonstrate the generalizability of our results in \textbf{RQ5} by extending the evaluation to additional benchmarks.

\subsection{Benchmarks}


We use the TPC-H benchmark \cite{tpch}, a standard decision support and OLAP (Online Analytical Processing) workload.
TPC-H was selected for three key reasons. First, it provides a realistic and domain-representative workload. Second, it is widely used in database research as a standard benchmark for evaluating query optimisers and related techniques \cite{dreseler2020tpch}. Finally, it has been employed by most prior work on LLM-assisted or search-based query optimisation, including R-Bot \cite{rbot}, QUITE \cite{quite}, and LLM-R\(^2\) \cite{llmr2}, ensuring our results are directly comparable to previous studies.
To assess whether ReGenSQL generalises beyond TPC-H, we additionally evaluate it on JOB~\cite{Leis2015} and DSB~\cite{Ding2021}.
JOB contains 113 multi-join queries over the highly correlated, real-world IMDb dataset, providing a challenging workload for join ordering and cardinality estimation. DSB extends TPC-DS with more complex data distributions and challenging query templates representative of modern decision-support workloads. Together, these benchmarks complement TPC-H with different data characteristics and query structures. 
New benchmarks continue to emerge as the community develops more evaluation settings.
One recent example is SQL-RewriteBench~\cite{Long2026}. Unlike JOB and DSB, its queries are intentionally modified to contain known rewriting opportunities and are assessed using benchmark-specific correctness checks and scoring metrics
A fair evaluation of ReGenSQL would therefore require a dedicated integration and separate experimental protocol.
We leave this correctness-gated capability evaluation for future work.

\subsection{Hyperparameter Tuning}
\label{sec:tuning}
We conducted preliminary studies to tune the hyperparameters of the genetic improvement (GI) algorithm. As described in Section~3.2, the optimiser depends on several key parameters: \emph{population size}, \emph{mutation rate}, and \emph{crossover rate}. These parameters play a critical role in balancing exploration and exploitation during search and therefore directly impact both efficiency and effectiveness.

To identify suitable parameter values for the query optimisation setting, we designed a series of controlled experiments using a representative subset of the TPC-H benchmark. Specifically, we selected all 22 query templates provided by TPC-H, each of which captures a different query pattern, ensuring that the subset reflects the full diversity of the workload. This corresponds to half of the dataset used for the main experiments, making it a cost-effective yet representative testbed for tuning.  

The experiments systematically varied one parameter at a time while keeping the others fixed at their default values (population size = 100, mutation rate = 0.1, crossover rate = 0.8). In particular, we tested crossover probabilities (0.8, 0.6, 0.4, 0.2), mutation rates (0.1, 0.3, 0.5, 0.7), and population sizes (100, 75, 50, 25), while the number of generations was held constant at 20. The choice of 20 generations was motivated by prior work in genetic algorithms, which shows that most fitness improvements tend to occur in the early generations, with diminishing returns after a modest number of iterations \cite{eiben2003introduction,langdon2015optimisation}.

The rationale behind these preliminary experiments was twofold: first, to ensure that the GA is well-calibrated for the query rewrite optimisation problem; and second, to avoid biases in later evaluations by selecting hyperparameters that offer a good trade-off between convergence speed and solution quality. The selected values from this tuning process were then fixed for the main experiments described in the following sections.

\subsection{Experimental Setup}

\parhead{Testbed.} All experiments were conducted on a dedicated physical server running Rocky Linux 9.6 (kernel 5.14.0). The machine is equipped with an AMD Ryzen 7 7700X CPU, providing 8 physical cores and 16 threads, and 62 GB of RAM. Storage is provided by a 1.8 TB NVMe SSD, ensuring high I/O throughput. Query execution was performed using PostgreSQL v14.18. For GPU-accelerated tasks such as LLM inference, we employed an NVIDIA GeForce RTX 4070 Ti SUPER with 16 GB of VRAM. This setup ensures that our evaluation results are not limited by hardware bottlenecks.  

\parhead{Baseline.} We compare ReGenSQL against a state-of-the-art LLM-based query rewriting system, R-Bot \cite{rbot}. This was selected as the baseline because prior work has shown it to significantly outperform simpler methods such as LearnedRewrite and baseline LLM prompting. It was also deployed in an industrial setting. Other recent systems (QUITE \cite{quite}, LITHE \cite{lithe}, GenRewrite \cite{genrewrite}) were considered but could not be included in our evaluation as their implementations were either not publicly available or missing permissive licenses at the time of this study.

\parhead{LLM models.}
Our objective was to evaluate the contribution and tradeoffs of LLM guidance to evolutionary query-rewrite search rather than to benchmark the latest language models. 
As such, ReGenSQL is backbone-agnostic by design: the LLM acts as a replaceable source of candidate rewrites for population initialisation, while the rule representation, evolutionary operators, and fitness evaluation remain unchanged.

In the hybrid configurations, LLM-generated rewrites are added to the initial population, broadening the set of starting points from which GI explores possible transformations. Although the selected backbone can influence the quality and diversity of these candidates impacting the regions explored, the subsequent search and selection process remains unchanged.
The GI-only configuration provides a reference for evaluating the same evolutionary process without LLM-informed initialisation.

We selected models from two widely used generative model families, GPT and Llama, to contrast commercial and accessible open-weight deployment profiles.
Within the GPT family, we chose GPT-4o~\cite{openai2024gpt4o} because it was used in the evaluation of the R-Bot baseline. Within the Llama family, we selected Llama-3:8B~\cite{touvron2023llama} as a smaller open-weight model that can be deployed locally on modest hardware.
Our selection of GPT-4o and Llama-3 was further motivated by a recent empirical study that evaluated models from both families for direct query optimisation and reported performance improvements on a synthetic SQL Server benchmark~\cite{Naboka2026}.
Together, these models allow ReGenSQL to be evaluated under different levels of model capacity, accessibility, and deployment cost.

A Qwen-based embedding model \cite{bai2023qwen} was used exclusively for semantic retrieval within R-Bot’s retrieval-augmented generation component, enabling efficient retrieval of relevant rewrite cases.
Model configurations were held fixed throughout the experiments to provide controlled and reproducible comparison without coupling the evaluation to rapidly changing model rankings.

\parhead{Experiment runs.}
We evaluate three configuration categories. (i) \emph{Baseline}, using R-Bot with either Llama-3:8B or GPT-4o. (ii) \emph{GI-only}, applying Genetic Improvement with either estimated cost fitness (ECF) or execution latency fitness (ELF). (iii) \emph{Hybrid LLM+GI}, in which GPT-4o or Llama-3:8B guides the GI process under ECF or ELF. The full configuration set is evaluated on 44 TPC-H queries generated from 22 templates. To assess cross-benchmark generalisability, we additionally evaluate R-Bot, the best-performing GI-only setting, and Llama-3:8B-guided GI with ELF on the complete DSB and JOB workloads, comprising 76 and 113 queries, respectively. These configurations were selected based on the TPC-H results and applied without benchmark-specific retuning.
Of the two LLM backbones considered in this study, Llama-3:8B was selected for this expanded evaluation because it could be deployed locally without API charges, making the additional experiments feasible within the available project budget.
Keeping the model fixed in this experiment also controls for model choice, allowing the cross-benchmark evaluation to focus on workload transfer rather than differences between LLM backbones.

\parhead{Evaluation metrics.} We assess performance using eight metrics. (i) \textit{Query execution latency}, the runtime of executing a query (original or rewritten) on PostgreSQL. (ii) \textit{Query rewrite latency}, the time taken by the optimiser to produce a rewritten query. (iii) \textit{Query overall latency}, the total time to both rewrite and execute the query. (iv) \textit{Query improvement percentage}, the relative reduction in execution time of the rewritten query compared to the original. (v) \textit{Median and mean execution time reduction}, summarising overall performance gains across all queries. (vi) \textit{Percentile improvements (75th, 90th, 95th)}, highlighting tail-case performance gains. (vii) \textit{Number of queries improved}, the count of queries for which the rewritten version executes faster than the original, with performance differences confirmed using two-tailed paired \emph{t}-tests. (viii) \textit{Fitness Plateau Length}, the maximum number of consecutive generations during which the best individual’s fitness does not improve significantly. Formally, if \(f_t\) denotes the best fitness at generation \(t\), the plateau length \(L\) is defined as:
\[
L = \max \{ k : |f_{t+i} - f_t| < \epsilon \ \ \forall \ i = 1, \ldots, k \},
\]
where \(\epsilon = 0.001\) is the significance threshold used in our experiments.

\parhead{Evaluation approach.} For each query, we compare the execution time of the original query with its rewritten version. If a rewrite leads to an improvement, the rewritten query’s latency is reported; otherwise, the original query’s latency is retained. To avoid impractical runtimes, a timeout of 300 seconds was imposed on query execution; queries exceeding this limit were terminated and their execution time recorded as 300 seconds. To account for runtime variability, each query execution is repeated five times, with the best and worst outliers removed before computing the average. Additionally, the execution time of each query is cached to ensure that when two optimisation approaches produce the same rewritten query, it is evaluated fairly. Finally, statistical significance of performance improvements is assessed using two-tailed paired \emph{t}-tests \cite{janez2006statsical}, with the significance threshold set to \(p = 0.05\), as is standard in the literature.

\section{Results}

In this section, we present our experimental results, organised around five research questions. 

\subsection{Preliminary Experiments}

\Cref{tab:preliminary-experiments} reports the results of a set of preliminary experiments aimed at identifying suitable hyperparameter values for the GI algorithm.  
For crossover rate, higher values generally improved query effectiveness, with a rate of 0.8 yielding the best mean improvement (15.91\%) and time reduction (40.02\%), albeit with slightly higher rewrite latency.  
For the mutation rate, performance peaked at 0.5 with the highest mean improvement (16.76\%) and strongest time reduction (39.73\%), although this setting also introduced greater latency compared to lower rates.  
Population size had the most pronounced effect: while a size of 25 minimized rewrite latency (3.12s), a size of 50 achieved the best overall balance, delivering the highest mean improvement (17.03\%) and the largest number of improved queries (7) with competitive latency.

Based on these results, a crossover rate of 0.8, mutation rate of 0.5, and population size of 50 were selected for subsequent experiments as they provided the strongest effectiveness/efficiency trade-off.

\begin{table}[!t]
\centering
\caption{Preliminary experiments evaluating different GI hyperparameter settings.}
\label{tab:preliminary-experiments}
\setlength{\tabcolsep}{1pt}%
\renewcommand{\arraystretch}{1.2}%
\resizebox{\columnwidth}{!}{%
\begin{tabular}{lcccccc}
\toprule
\multicolumn{1}{c}{Hyperparameter} & Value & 
\makecell{Mean \\ Improvement (\%)} & 
\makecell{Improved \\ Queries (\#)} & 
\makecell{Mean Time \\ Reduction (\%)} & 
\makecell{Mean Rewrite \\ Latency (s)} \\
\midrule
Crossover rate & 0.2 & 15.19\% & 4 & 38.73\%  & \textbf{8.53} \\
Crossover rate & 0.4 & 15.71\% & \textbf{6} & 38.86\% & 9.24 \\
Crossover rate & 0.6 & 15.26\% & 4 & 38.53\% & 9.71 \\
Crossover rate & 0.8 & \textbf{15.91\%} & 5 & \textbf{40.02\%} & 9.77 \\
\midrule
Mutation rate & 0.1 & 15.82\% & 5 & 39.65\% & \textbf{6.47} \\
Mutation rate & 0.3 & 16.27\% & 5 & 39.62\% & 8.43 \\
Mutation rate & 0.5 & \textbf{16.76\%} & 5 & \textbf{39.73\%} & 10.61 \\
Mutation rate & 0.7 & 15.97\% & \textbf{6} & 38.34\% & 12.59 \\
\midrule
Population size & 25 & 16.49\% & 5 & 40.07\% & \textbf{3.12} \\
Population size & 50 & \textbf{17.03\%} & \textbf{7} & \textbf{40.10\%} & 5.23 \\
Population size & 75 & 16.63\% & 7 & 39.01\% & 7.85 \\
Population size & 100 & 16.76\% & 5 & 39.73\% & 10.61 \\
\bottomrule
\end{tabular}
}
\end{table}

\begin{table}[!t]
\centering
\caption{Comparison of query execution latency (seconds) on TPC-H 10x using different approaches.}
\label{tab:execution-latency}
\setlength{\tabcolsep}{6pt}%
\renewcommand{\arraystretch}{1.4}%
\resizebox{\columnwidth}{!}{
\begin{tabular}{ccccc}
\toprule
\multicolumn{1}{c}{Query Execution Latency (s)} & \multicolumn{4}{c}{TPC-H 10x} \\
\cmidrule(lr){1-1}\cmidrule(lr){2-5}
Approach & Mean & Median & 75th & 95th \\
\midrule
Original query & 113.26 & 14.52 & 300.00 & 300.00 \\
\midrule
R-Bot (GPT-4o) & 56.89 (\(\downarrow\) 49.77\%) & 9.70 (\(\downarrow\) 33.20\%) & 300.00 (\(\downarrow\) 0.00\%) & 300.00 (\(\downarrow\) 0.00\%) \\
R-Bot (Llama3) & 88.63 (\(\downarrow\) 21.75\%) & 12.49 (\(\downarrow\) 13.98\%) & 300.00 (\(\downarrow\) 0.00\%) & 300.00 (\(\downarrow\) 0.00\%) \\
\midrule
ReGenSQL (GI-Only, ECF) & 69.82 (\(\downarrow\) 38.35\%) & 10.57 (\(\downarrow\) 27.20\%) & 52.24 (\(\downarrow\) 82.59\%) & 300.00 (\(\downarrow\) 0.00\%) \\
ReGenSQL (GI-Only, ELF) & 56.51 (\(\downarrow\) 50.10\%) & 8.84 (\(\downarrow\) 39.10\%) & 27.75 (\(\downarrow\) 90.80\%) & 300.00 (\(\downarrow\) 0.00\%) \\
ReGenSQL (GPT-4o+GI, ECF) & 69.72 (\(\downarrow\) 38.44\%) & 10.83 (\(\downarrow\) 25.41\%) & 53.22 (\(\downarrow\) 82.26\%) & 300.00 (\(\downarrow\) 0.00\%) \\
ReGenSQL (GPT-4o+GI, ELF) & 56.13 (\(\downarrow\) 50.44\%) & 8.78 (\(\downarrow\) 39.53\%) & 27.17 (\(\downarrow\) 90.94\%) & 300.00 (\(\downarrow\) 0.00\%) \\
ReGenSQL (Llama3+GI, ECF) & 69.87 (\(\downarrow\) 38.31\%) & 10.76 (\(\downarrow\) 25.90\%) & 52.93 (\(\downarrow\) 82.36\%) & 300.00 (\(\downarrow\) 0.00\%) \\
ReGenSQL (Llama3+GI, ELF) & \textbf{56.06 (\(\downarrow\) 50.50\%)} & \textbf{8.76 (\(\downarrow\) 39.67\%)} & \textbf{27.12 (\(\downarrow\) 90.96\%)} & \textbf{300.00 (\(\downarrow\) 0.00\%)} \\
\bottomrule
\end{tabular}
}
\end{table}

\begin{figure}[!t]
    \centering
    \includegraphics[width=0.8\linewidth]{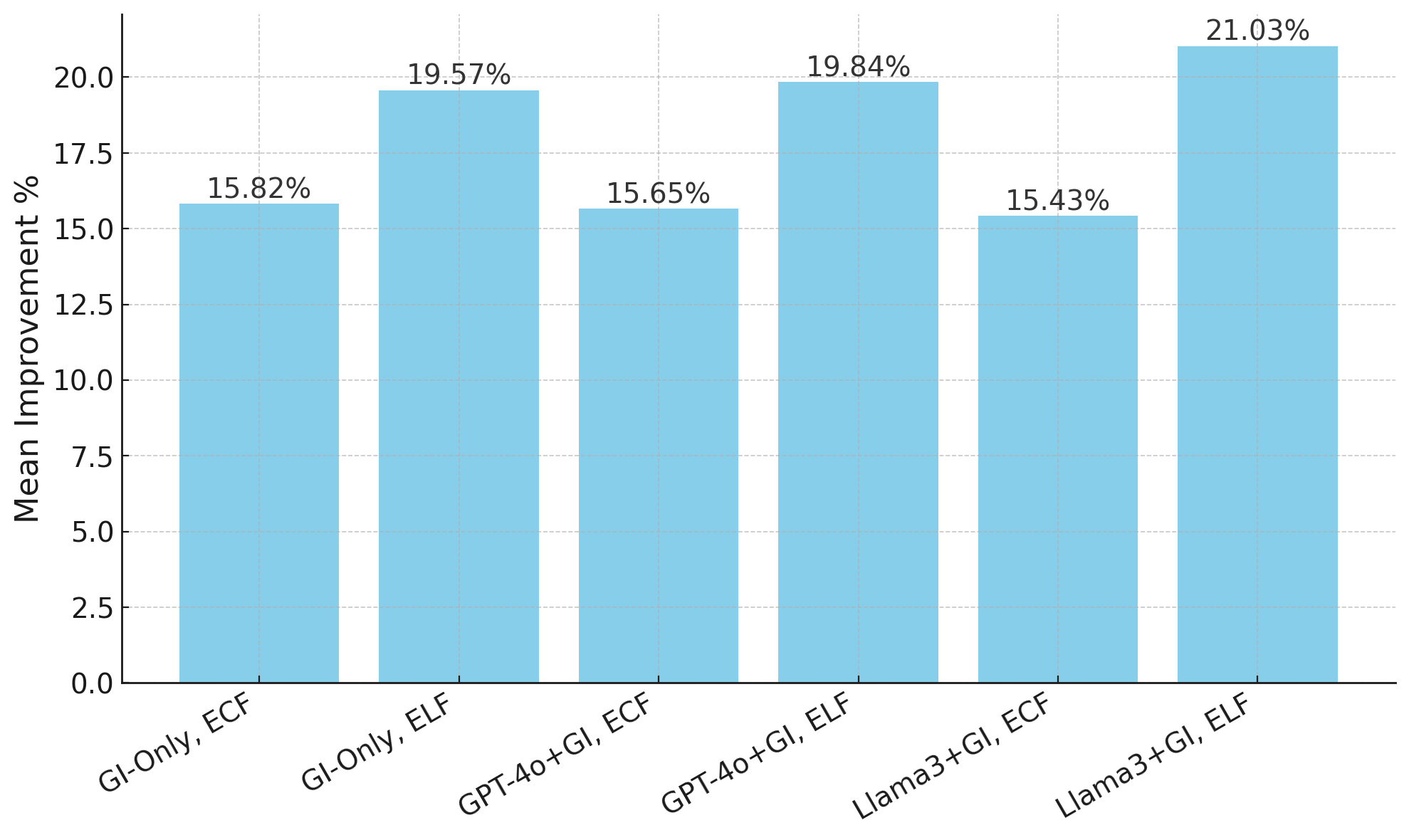}
    \caption{Mean query improvement percentage per ReGenSQL query optimisation approach on TPC-H 10x.}
    \label{fig:mean-improvement}
\end{figure}

\subsection{RQ1: Effectiveness}

\begin{figure}[!t]
    \centering
    \includegraphics[width=\linewidth,height=0.25\textheight]{ 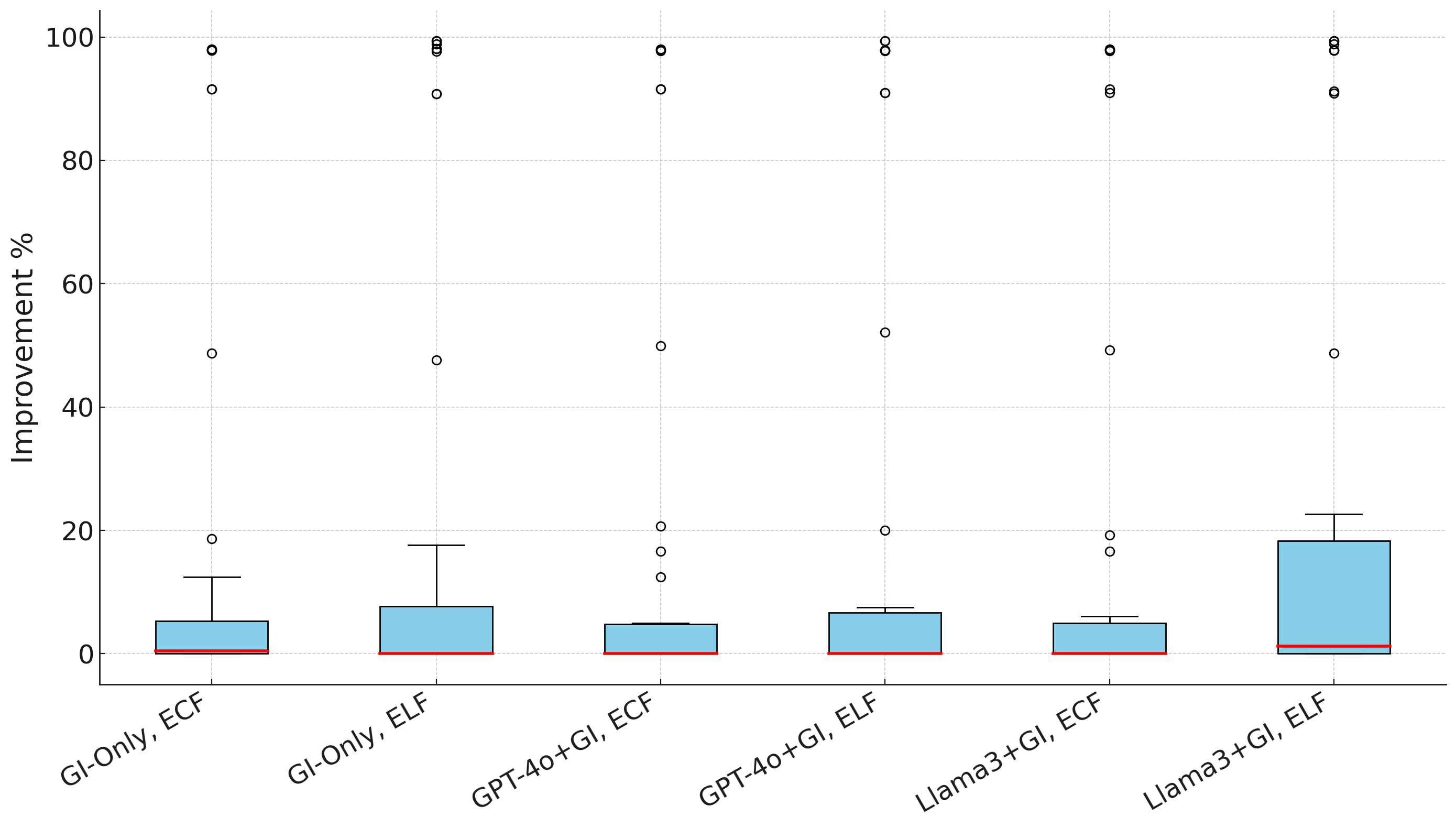}
    \caption{Distribution of query improvement percentages per ReGenSQL optimisation approach on TPC-H 10x.}
    \label{fig:improvement-boxplot}
\end{figure}

We first evaluate whether ReGenSQL delivers measurable performance improvements over unoptimised queries. 
\Cref{tab:execution-latency} reports mean, median, 75th, and 95th percentile execution times across all 44 TPC-H queries, 
while \Cref{fig:mean-improvement} shows mean percentage improvement per approach and 
\Cref{fig:improvement-boxplot} illustrates the distribution of improvements across individual queries. 
\Cref{tab:improved-queries-count} further summarises the number of queries improved under each configuration.

The best-performing configuration is \textbf{Llama3+GI, ELF}, 
which combines an open-weight Llama3 model with Genetic Improvement guided by \textit{Execution Latency Fitness (ELF)}. 
This approach achieved a 50.5\% reduction in mean execution time, a 39.7\% reduction in median latency, and a 91.0\% reduction in 75th percentile latency. 
It also improved the largest share of queries, optimising 17/44 (38.64\%), as shown in \Cref{tab:improved-queries-count}. 
In addition, it exhibits the best distribution of improvements (\Cref{fig:improvement-boxplot}), 
indicating broader coverage across queries rather than gains being concentrated in only a few cases.

A notable trend is that the 75th percentile execution times are consistently reduced more than the mean, with reductions exceeding 80-90\% across most approaches (\Cref{tab:execution-latency}), while the 95th percentile shows no reduction. This suggests that ReGenSQL is highly effective at reducing latency for the majority of queries, but struggles with the hardest cases. These cases stem from limitations in the Apache Calcite rewriter, which cannot be applied uniformly across all query structures. In other words, whenever a valid sequence of rewrite rules exists that can efficiently transform a query, ReGenSQL is able to identify an optimal or near-optimal sequence, but only if such a sequence is available.

Comparing fitness functions, we observe that \textit{Execution Latency Fitness (ELF)} consistently outperforms \textit{Estimated Cost Fitness (ECF)}. 
For instance, the GI-only configuration with ELF reduced mean execution time by 50.1\%, compared to 38.4\% with ECF. 
This discrepancy stems from inaccuracies in PostgreSQL’s cost model, which can mislead the optimiser when used as a objective. 
Directly optimising for execution latency therefore provides more reliable improvements.

\begin{tcolorbox}[colback=gray!5,colframe=gray!40!black,title=RQ1 Key Findings]
ReGenSQL delivers measurable performance improvements over unoptimised queries. 
The best configuration (Llama3+GI, ELF) reduced mean, median, and 75th percentile latency by 50.5\%, 39.7\%, and 91.0\%, respectively, and showed the broadest distribution of improvements. 
\end{tcolorbox}

\begin{table}[t]
\centering
\caption{Number of queries improved (out of 44) on TPC-H 10x.}
\label{tab:improved-queries-count}
\setlength{\tabcolsep}{6pt}%
\renewcommand{\arraystretch}{1.3}%
\resizebox{0.9\columnwidth}{!}{
\begin{tabular}{ccc}
\toprule
\multicolumn{1}{c}{Improved (\#Queries)} & \multicolumn{2}{c}{TPC-H 10x} \\
\cmidrule(lr){1-1}\cmidrule(lr){2-3}
Approach & Improved \# & Improved (\%) \\
\midrule
R-Bot (GPT-4o) & 11 & 25.00\% \\
R-Bot (Llama3) & 7 & 15.91\% \\
\midrule
ReGenSQL (GI-Only, ECF) & 14 & 31.82\% \\
ReGenSQL (GI-Only, ELF) & 11 & 25.00\% \\
ReGenSQL (GPT-4o+GI, ECF) & 10 & 22.73\% \\
ReGenSQL (GPT-4o+GI, ELF) & 13 & 29.55\% \\
ReGenSQL (Llama3+GI, ECF) & 11 & 25.00\% \\
ReGenSQL (Llama3+GI, ELF) & \textbf{17} & \textbf{38.64\%} \\
\bottomrule
\end{tabular}
}
\end{table}

\subsection{RQ2: Efficiency}

\begin{figure}[t]
    \centering
    \includegraphics[width=0.9\columnwidth,height=0.25\textheight]{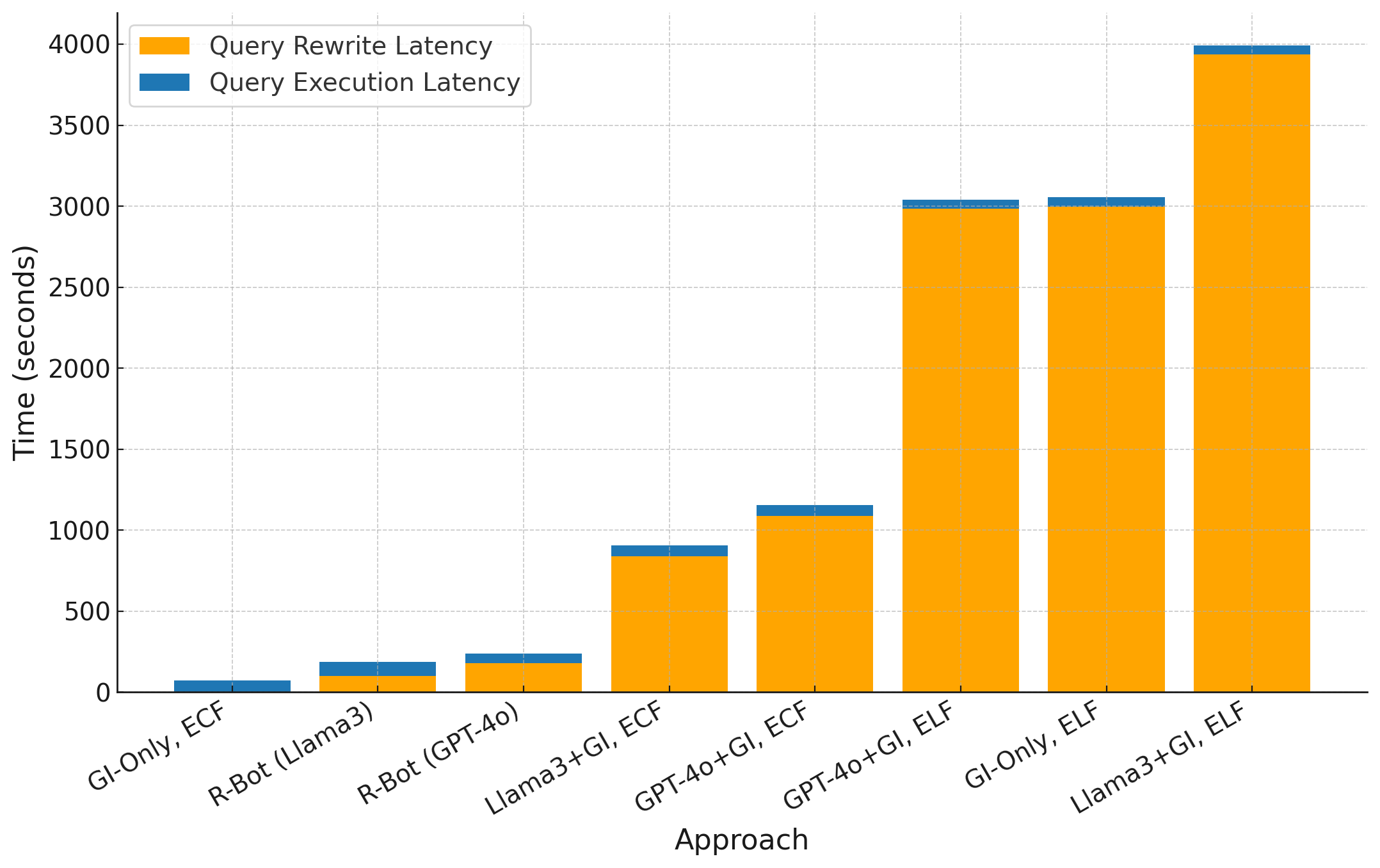}
    \caption{Overall query latency (seconds), including rewrite and execution latencies, on TPC-H 10x across different approaches.}
    \label{fig:overall-latency}
\end{figure}

\begin{figure}[t]
    \centering
    \includegraphics[width=\columnwidth,height=0.22\textheight]{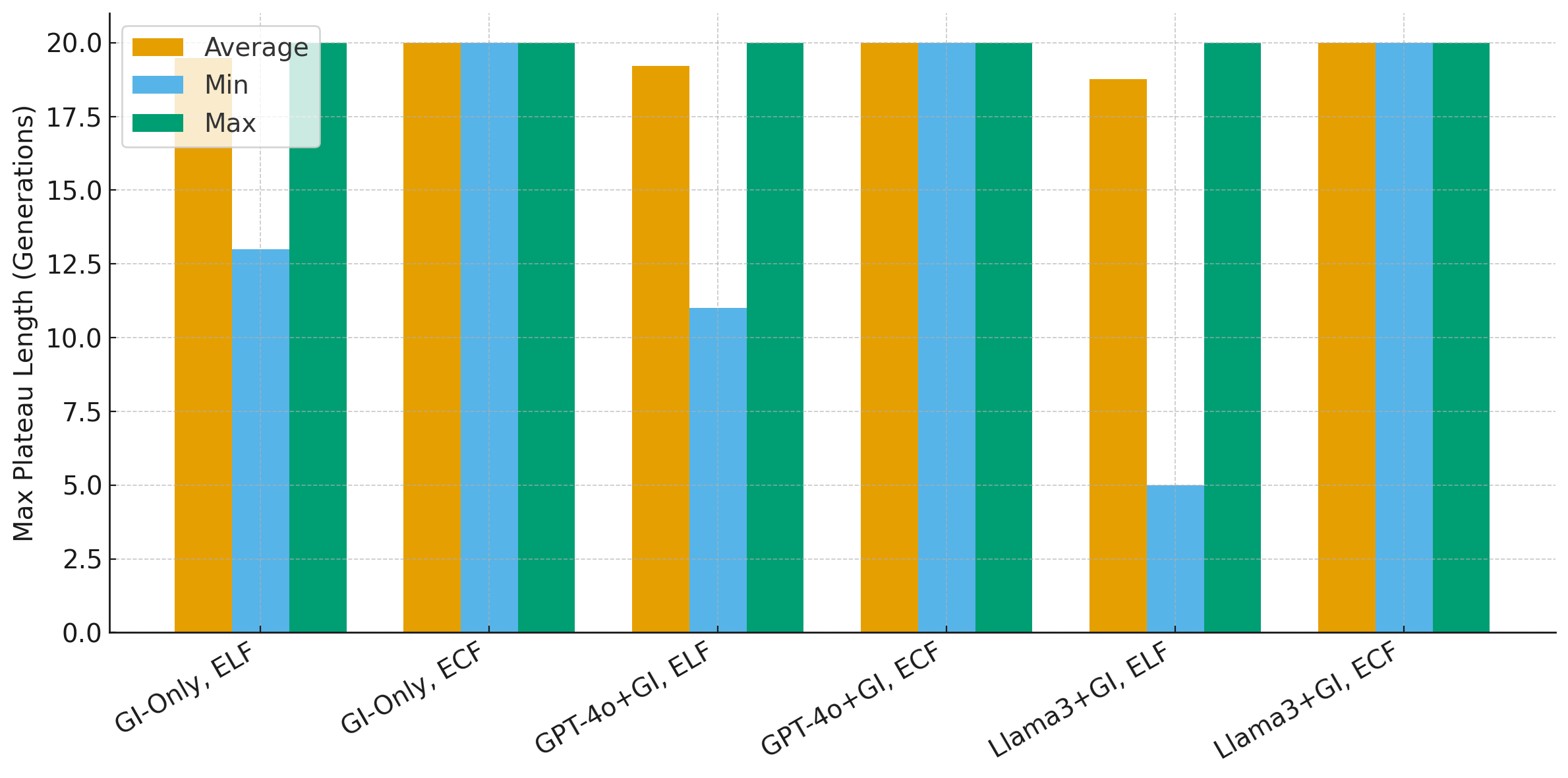}
    \caption{Fitness plateau lengths on TPC-H 10x across ReGenSQL approaches, showing average, minimum, and maximum values.}
    \label{fig:max-plateau-length}
\end{figure}

\Cref{tab:rewrite-latency} and \Cref{fig:overall-latency} compare the query rewrite and overall query latencies across approaches, while \Cref{fig:max-plateau-length} reports the maximum fitness plateau lengths. The results highlight a clear trade-off between efficiency and effectiveness in the design of ReGenSQL.

ReGenSQL with GI-Only, ECF is by far the fastest approach in terms of query rewrite latency, achieving a mean of only 5.05s. This is nearly \textbf{166x} faster than the next fastest approach (Llama3+GI, ECF, mean 838s). The performance advantage arises from two factors: (i) the lightweight runtime of the estimated cost function (ECF) compared to query execution (ELF), and (ii) the absence of LLM inference overhead. However, this efficiency comes at the cost of reduced effectiveness: GI-Only, ECF achieves a mean execution time reduction of 38.35\%, which is about 12\% less effective than the strongest ELF-based approaches. Nonetheless, its runtime is nearly three orders of magnitude faster, offering significant optimisation overhead savings.

The overall query latency histogram (\Cref{fig:overall-latency}) illustrates this trade-off clearly. For GI-Only, ECF, latency is dominated by the query execution itself, while optimisation overhead is negligible. In contrast, for approaches incorporating ELF and/or LLM guidance, rewrite latency dominates, often dwarfing the execution latency. This positions GI-Only, ECF as the most efficient option when optimisation overhead is the primary concern, whereas ELF-based strategies can be favoured when effectiveness (i.e., execution time reduction) is critical. ReGenSQL thus adapts to differing priorities: quick and efficient rewrites for efficiency-driven scenarios, or more intensive rewrites for maximum effectiveness.

Interestingly, the GPT-4o approach achieved lower query rewrite latency than Llama3 (\Cref{tab:rewrite-latency}. This is likely because the higher-quality LLM generates a less diverse initial population, which produces more similar rewrites, thereby reducing the number of queries that must be executed for fitness evaluation.

Finally, convergence analysis (\Cref{fig:max-plateau-length}) shows that most approaches converge quickly, with average fitness plateau lengths above 18 generations. This suggests that applying early stopping criteria could further reduce query rewrite latency without significant loss of effectiveness, making ReGenSQL even more efficient in practice.

\begin{table}[t]
\centering
\caption{Comparison of query rewrite latency (seconds) on TPC-H 10x using different approaches.}
\label{tab:rewrite-latency}
\setlength{\tabcolsep}{4pt}%
\renewcommand{\arraystretch}{1.4}%
\resizebox{0.9\columnwidth}{!}{%
\begin{tabular}{ccccc}
\toprule
\multicolumn{1}{c}{Query Rewrite Latency (s)} & \multicolumn{4}{c}{TPC-H 10x} \\
\cmidrule(lr){1-1}\cmidrule(lr){2-5}
Approach & Mean & Median & 75th & 95th \\
\midrule
R-Bot (GPT-4o) & 179.66 & 175.82 & 222.05 & 275.46 \\
R-Bot (Llama3) & 99.16 & 68.49 & 108.93 & 192.19 \\
\midrule
ReGenSQL (GI-Only, ECF) & \textbf{5.05} & \textbf{4.84} & \textbf{6.45} & \textbf{9.14} \\
ReGenSQL (GI-Only, ELF) & 2997.34 & 718.57 & 3515.43 & 17995.91 \\
ReGenSQL (GPT-4o+GI, ECF) & 1086.54 & 1098.80 & 1218.44 & 1350.95 \\
ReGenSQL (GPT-4o+GI, ELF) & 2983.71 & 1884.23 & 4044.55 & 8972.37 \\
ReGenSQL (Llama3+GI, ECF) & 837.96 & 876.24 & 953.42 & 1419.48 \\
ReGenSQL (Llama3+GI, ELF) & 3937.74 & 1855.34 & 5091.09 & 14590.73 \\
\bottomrule
\end{tabular}
}
\end{table}

\begin{tcolorbox}[colback=gray!10,colframe=black,title=RQ2 Key Findings]
ReGenSQL balances efficiency and effectiveness. 
GI-Only with ECF achieves a mean rewrite latency of just 5.05s, while reducing execution time by 38.35\%. ELF-based methods achieve up to 50.5\% reduction but incur nearly three orders of magnitude higher optimisation latency.
\end{tcolorbox}

\subsection{RQ3: Comparative Performance}

\Cref{tab:execution-latency} and \Cref{tab:improved-queries-count} present the comparative effectiveness of ReGenSQL and state-of-the-art stand-alone LLM-based optimiser (R-Bot). Across all ELF-based configurations, ReGenSQL consistently outperforms R-Bot in query execution latency reduction. The best-performing configuration, ReGenSQL (Llama3+GI, ELF), achieves a 50.50\% mean reduction, compared to 49.77\% for R-Bot (GPT-4o) and only 21.75\% for R-Bot (Llama3). At the median, ReGenSQL reduces execution latency by 39.67\%, again exceeding R-Bot (GPT-4o, 33.20\%) and R-Bot (Llama3, 13.98\%). More strikingly, at the 75th percentile ReGenSQL (Llama3+GI, ELF) achieves 90.96\% reduction, while both R-Bot variants show no improvement at this tail. These results suggest that ReGenSQL achieves broader coverage across query types, delivering consistent benefits rather than being restricted to a subset of queries. The improvements are also reflected in \Cref{tab:improved-queries-count}, where ReGenSQL (Llama3+GI, ELF) improved 17 queries (38.64\%) out of 44, compared to 11 (25.00\%) for R-Bot (GPT-4o) and only 7 (15.91\%) for R-Bot (Llama3). 

The results also highlight the dependence of R-Bot’s effectiveness on model size and quality. The mean execution time reduction for R-Bot (Llama3) is only 21.75\%, nearly halved compared to 49.77\% for R-Bot (GPT-4o), with a median reduction of 13.98\%, no improvement at the 75th percentile and with just 7 queries  (15.91\%) improved. By contrast, ReGenSQL achieves substantially stronger results even when guided by the smaller Llama3 model or without any LLM support. For instance, the pure GI configuration of ReGenSQL (GI-Only, ECF), achieves a 38.35\% mean reduction, 27.20\% median reduction, and 82.59\% at the 75th percentile, with 14 queries (31.82\%) improved. This indicates that ReGenSQL is not only more effective but also more resource-efficient, as it avoids the high computational and financial costs of large LLMs while consistently yielding stronger improvements across a broader set of queries.

Turning to efficiency, \Cref{tab:rewrite-latency} (rewrite latency) and \Cref{fig:overall-latency} (overall latency) reveal notable trade-offs. ReGenSQL (GI-Only, ECF) achieves extremely low rewrite times, with a mean latency of only 5.05s, which is nearly 36$\times$ faster than R-Bot (GPT-4o, 179.66s) and 20x faster than R-Bot (Llama3, 99.16s). This demonstrates the advantage of a purely GI-based approach in terms of optimisation overhead. By contrast, configurations that combine LLMs with GI or employ the ELF fitness function incur substantially higher rewrite latencies, sometimes an order of magnitude higher than R-Bot. 

\begin{tcolorbox}[colback=gray!10,colframe=black,title=RQ3 Key Findings]
ReGenSQL outperforms R-Bot in terms of effectiveness, achieving higher execution-time reductions and improving more queries than R-Bot. In terms of efficiency, ReGenSQL (GI-Only, ECF) is significantly faster than R-Bot in rewrite latency, though ELF-based and LLM-guided variants introduce higher optimisation overhead. 
\end{tcolorbox}

\subsection{RQ4: LLM Contribution}

We compare the hybrid LLM-guided variants against the GI-only baseline, focusing on both \emph{effectiveness} and \emph{efficiency}.  

\parhead{Effectiveness.} Across execution-time reductions (\Cref{tab:execution-latency}), LLM guidance yields only marginal benefits. For example, with ELF-based optimisation, GI-only achieves mean, median, and 75th percentile reductions of 50.1\%, 39.1\%, and 90.8\% respectively, compared to 50.5\%, 39.7\%, and 91.0\% with Llama3+GI. These differences remain below 1\%, indicating that GI alone is already capable of effectively exploring the transformation space. The distribution of improvements (\Cref{fig:improvement-boxplot}) similarly shows little added value from LLMs on most queries. In terms of the number of improved queries (\Cref{tab:improved-queries-count}), results diverge by fitness type. Under ECF, LLM-guided variants improved fewer queries (14 for GI-only versus 10 with GPT-4o+GI and 11 with Llama3+GI), suggesting that the restricted initial populations hindered exploration when fitness inaccuracies misled the search. By contrast, under ELF, LLM guidance increased the number of improved queries from 11 to 13 (GPT-4o) and 17 (Llama3), showing stronger benefits when the fitness function reliably reflected execution costs. Notably, Llama3 outperformed GPT-4o here, likely due to its more diverse initial population providing better coverage of the search space.  

\parhead{Efficiency.} The efficiency impact of LLMs varies sharply across settings (\Cref{tab:rewrite-latency}, \Cref{fig:overall-latency}). For ECF-based optimisation, LLMs introduced heavy rewrite latency overheads, rising from 5.05s (GI-only) to 1087s (GPT-4o) and 838s (Llama3). For ELF, GPT-4o added no extra overhead (2997s vs.\ 2984s), as inference costs were offset by fewer query executions from its less diverse initial population. Conversely, Llama3 increased latency (2997s vs.\ 3938s), since its broader diversity required more queries to be evaluated. 

\begin{tcolorbox}[colback=gray!10,colframe=black,title=RQ4 Key Findings]
LLM guidance provided only marginal gains in execution-time reduction (<1\%) and often introduced substantial efficiency costs, though it increased the number of improved queries under accurate fitness evaluation (ELF). GI alone proved highly effective, with LLMs offering situational rather than consistent benefits.
\end{tcolorbox}

The results demonstrate a clear efficiency–effectiveness trade-off in query optimisation. GI-only with estimated cost fitness (ECF) provides extremely low rewrite latency, making it well-suited for efficiency-critical settings such as interactive or online optimisation. In contrast, ELF-based methods, especially when combined with LLM guidance, deliver stronger execution-time reductions but incur substantially higher optimisation overhead, positioning them better for offline or batch workloads. The contribution of LLMs proved situational: they increased query coverage under accurate fitness evaluation but rarely improved mean latency and often added significant inference costs. This suggests their value lies in complementing, rather than replacing, systematic GI search. Taken together, these findings suggest that ReGenSQL is adaptable to diverse application needs, and that classical GI remains a strong baseline for lightweight optimisation while hybrid GI+LLM strategies offer targeted benefits when effectiveness is prioritised.

\subsection{RQ5: Generalisability}

\begin{table}[t]
\centering
\caption{Number of queries improved on JOB and DSB.}
\label{tab:rq5-res}
\setlength{\tabcolsep}{6pt}%
\renewcommand{\arraystretch}{1.3}%
\resizebox{\columnwidth}{!}{
\begin{tabular}{llcc|cccc}
\toprule
Dataset & Approach & Improved \# & Improved (\%) & \multicolumn{3}{c}{Query rewrite latency (s)} \\
& & & & Mean & Median & 95th \\
\midrule
DSB & ReGenSQL (GI-Only) &  31 & 40.79\% & 1947.22 & 61.59 & 8208.04 \\
(76 & ReGenSQL (GI + Llama3) & 38 & 50\% & 1470.6 & 851.76 & 7144.07 \\
queries) & ReGenSQL (R-Bot (Llama3)) &  10 & 13.16\% & 246.65 & 90.38 & 1459.99\\
\midrule
JOB & ReGenSQL (GI-Only) & 26 & 23\% & 180.37 & 26.85 & 1182.36\\
(113 & ReGenSQL (GI + Llama3) & 24 & 21.24\% & 1169.98 & 920.81 & 3630.2\\
queries) & ReGenSQL (R-Bot (Llama3)) & 4 & 3.54\% & 2701.37 & 273.58 & 8098.66\\
\bottomrule
\end{tabular}
}
\end{table}

To assess whether ReGenSQL’s performance generalises beyond TPC-H, we evaluated the best-performing GI-only and LLM-guided GI configurations on two additional benchmarks: DSB and JOB. These configurations were compared with the stand-alone R-Bot baseline. Table~\ref{tab:rq5-res} reports the number and percentage of queries improved, together with the mean, median, and 95th-percentile query rewrite latencies.

On DSB, ReGenSQL with Llama3-guided GI achieved the broadest query coverage, improving 38 of the 76 queries (50.00\%). The GI-only configuration improved 31 queries (40.79\%), while R-Bot improved only 10 (13.16\%). LLM guidance therefore increased coverage by 9.21 percentage points over GI-only and by 36.84 percentage points over R-Bot. This improvement came with additional optimisation overhead: R-Bot recorded the lowest mean rewrite latency at 246.65s, compared with 1,470.60s for Llama3+GI and 1,947.22s for GI-only. However, GI-only achieved the lowest median latency at 61.59s. The large differences between the mean and median latencies indicate a skewed distribution in which a relatively small number of queries incurred substantial rewrite costs.

On JOB, GI-only provided the strongest overall performance. It improved 26 of the 113 queries (23\%), compared with 24 (21.24\%) for Llama3+GI and only 4 (3.54\%) for R-Bot. GI-only was also the most efficient configuration, achieving mean, median, and 95th-percentile rewrite latencies of 180.37s, 26.85s, and 1,182.36s, respectively. In comparison, Llama3+GI recorded latencies of 1,169.98s, 920.81s, and 3,630.20s, while R-Bot recorded 2,701.37s, 273.58s, and 8,098.66s. Unlike on DSB, LLM guidance did not increase query coverage on JOB and introduced considerable rewrite overhead.

Taken together, these results show that ReGenSQL’s query-coverage advantage extends beyond TPC-H. Both ReGenSQL configurations improved substantially more queries than R-Bot on DSB and JOB. However, the relative performance of GI-only and LLM-guided GI varied across benchmarks. LLM guidance provided the highest coverage on DSB, whereas GI-only achieved slightly higher coverage and substantially lower rewrite latency on JOB. This indicates that the contribution of LLM guidance is query-dependent, while GI alone provides the most consistent balance between effectiveness and efficiency across the evaluated benchmarks.

\begin{tcolorbox}[colback=gray!10,colframe=black,title=RQ5 Key Findings]
ReGenSQL’s query-coverage advantage generalised to both DSB and JOB. It improved 40.79–50.00\% of DSB queries, compared with 13.16\% for R-Bot, and 21.24–23.00\% of JOB queries, compared with 3.54\% for R-Bot. LLM guidance increased coverage on DSB but not on JOB, demonstrating that its benefits depend on workload characteristics, while GI-only provided the most consistent efficiency–effectiveness trade-off.
\end{tcolorbox}

\section{Threats to Validity}

\paragraph{Internal Validity}
A primary concern is the accuracy of the fitness functions. 
When relying on PostgreSQL's estimated cost (ECF), inaccuracies in the cost model can mislead the optimiser and bias results. 
Although execution latency fitness (ELF) mitigates this risk by measuring actual runtimes, such measurements remain susceptible to noise introduced by caching effects, query planning variability, and system load. 
To reduce these risks, each query was executed multiple times, outliers were removed, and caching was applied across identical queries, but some residual variability may persist. Another internal threat arises from the experimental setup. 
All runs were conducted on a dedicated server to ensure consistency, yet sources of non-determinism remain. 
In particular, PostgreSQL may choose different physical execution plans for the same logical query across runs, and inference latency from large language models (LLMs) can vary depending on server conditions. 
While repeated trials and averaging were employed to mitigate this variability, it cannot be fully eliminated. 

\paragraph{External Validity}
The external validity of our results is constrained by the scope of the evaluation. 
We used the TPC-H, DSB, and JOB benchmarks which provide a widely adopted and varied representation.
However, as with any benchmark evaluation we cannot capture the full diversity of real-world query patterns.
Another limitation concerns the choice of database management system. 
All experiments were conducted using PostgreSQL v14, meaning that the observed performance trends may not directly generalise to commercial or cloud-native systems such as Oracle, SQL Server, or Snowflake, nor to newer PostgreSQL releases. 
Similarly, our LLM-guided configurations rely on GPT-4o and Llama-3; results may vary with different model families, smaller local models, or alternative retrieval corpora. 
This limitation does not affect the controlled comparisons between configurations using the same backbone, while the GI-only results provide evidence that ReGenSQL’s effectiveness does not depend entirely on LLM guidance.
Future work could address these factors to assess the generalisability of ReGenSQL across a broader range of environments.

\section{Related Work}
\label{sec:related}

\parhead{Rule-based systems.} Beyond traditional equivalence rules, recent work extends rule-based frameworks in several directions. WeTune \cite{wetune} discovers new rules automatically, while QueryBooster \cite{querybooster} introduces user-driven middleware for workload-specific rewrites. These systems demonstrate the enduring value of rule-based methods, as they guarantee correctness and produce interpretable rewrites. Yet their reliance on a fixed or manually discovered rule set limits coverage, leaving many optimisations unexplored. 
As query workloads become more diverse, the challenge shifts from simply applying known transformations to searching over large spaces of candidate rules and combinations, motivating approaches that go beyond static rule libraries.
Recent work has also examined whether established rewrite rules transfer to distributed environments~\cite{Zhao2025} by applying predicate pushdown, constant transfer, and subquery de-nesting through Sharding-JDBC and reports reduced execution times in a relational distributed database. However, the rules are selected in advance rather than searched or composed automatically.

\parhead{Machine learning approaches.} Reinforcement learning methods, such as LearnedRewrite \cite{zhou2021learnedrewrite}, use Monte Carlo Tree Search to guide rewrites with runtime-based rewards. These methods show promise but suffer from high exploration costs, dependence on training workloads, and difficulty generalising to complex queries. Deep learning–based systems such as Neo \cite{neooptimizer} predict query runtimes from execution features, replacing handcrafted cost models with neural predictors. While effective, they require large training datasets, are sensitive to workload shifts, and struggle to generalise across schemas or unseen queries. He et al. \cite{yu2020query} extend this line by proposing a learning-to-rewrite framework that combines SMT and sequence-to-sequence LSTM generators with a ranking phase guided by relevance. Their method outperforms traditional statistical approaches, especially on sparse queries, but still depends heavily on large-scale query logs and faces adaptation challenges.

\parhead{LLM-based query rewriting.} Large Language Models (LLMs) such as GPT-4 have recently been applied to SQL query rewriting, leveraging their ability to infer transformation rules and generate alternative formulations~\cite{rbot,genrewrite,lithe}. These systems vary in their reliance on external rule repositories and equivalence validation strategies. R-Bot~\cite{rbot} uses Calcite’s rule base with LLM-guided selection, GenRewrite~\cite{genrewrite} introduces Natural Language Rewrite Rules (NLR$^2$s) and a counterexample-guided refinement loop, LITHE~\cite{lithe} combines rule-based guidance with probabilistic scoring and Monte Carlo Tree Search, and QUITE~\cite{quite} integrates retrieval-augmented prompting with query rewriting. These systems show the potential of LLMs for adaptive and flexible optimisation but generally lack a dedicated search component capable of exploring multiple transformation paths, often settling on the first promising rewrite.
Naboka and Mazurova~\cite{Naboka2026} evaluate six LLMs on 100 deliberately suboptimal SQL Server queries, reporting substantial reductions in execution time and resource usage. However, their approach relies on direct LLM generation without systematic search or rule-based semantic guarantees. Their study also assesses direct LLM rewriting on a synthetic workload rather than presenting a standalone optimizer.

\parhead{Hybrid approaches.} 
Some recent systems seek to combine the guarantees of rule-based rewriting with the adaptivity of LLMs \cite{llmr2, rbot}. For example, R-Bot \cite{rbot} uses the LLM to select and sequence verified rules, avoiding the semantic drift of free-form generation while still exploring complex transformation sequences. Since not all equivalence-preserving rules improve performance, the LLM can prioritise those most likely to yield efficient plans. This hybrid paradigm highlights a promising balance of correctness and optimisation effectiveness, but remains limited in its ability to systematically search the transformation space. ReGenSQL addresses this gap.

\section{Conclusion}

This paper presented \textbf{ReGenSQL}, a hybrid framework that combines genetic improvement (GI) with retrieval-augmented LLM guidance for SQL query rewriting. By coupling evolutionary search with language model generation, ReGenSQL supports richer SQL constructs and enables systematic exploration of the query space.
Experiments on the TPC-H benchmark show that ReGenSQL achieves
substantial performance gains, reducing mean execution time by
up to 50.5\% and median latency by 39.7\%. Notably, the GI-only variant with estimated cost fitness (ECF) achieved 
competitive effectiveness while being up to 166x faster than ELF-based modes and nearly three orders of magnitude faster than LLM-guided modes, underscoring a clear efficiency–effectiveness trade-off. 
Evaluations on DSB and JOB further show that ReGenSQL’s benefits extend beyond TPC-H, improving up to 50.0\% and 23.0\% of queries, respectively, compared with 13.16\% and 3.54\% for the baseline.
Overall, LLM guidance provides workload-dependent benefits, while GI-only offers the most consistent balance between effectiveness and efficiency.
Our contributions are: (i) a modular framework that unites
evolutionary optimisation with LLM-informed seeding, (ii) an
extension of GI to complex SQL rewrites, and (iii) the first
empirical study quantifying trade-offs between GI-only, LLM-only, and hybrid approaches. These results establish GI as a robust optimisation strategy and highlight the potential of hybrid search when efficiency and adaptability are required.
Future work will evaluate ReGenSQL on larger workloads and across a wider range of database management systems and benchmarks to further assess its generalisability and practical applicability. In summary, ReGenSQL advances query optimisation by showing that evolutionary methods, with or without LLMs, can deliver scalable and resource-efficient performance gains.

\section*{Access to Artefacts}
\label{sec:artefacts}

The source code, data, and/or other artefacts have been made available at:
\url{https://github.com/hassan-kandil/ReGenSQL} and \url{https://github.com/carolhanna01/LLM4Rewrite}.


\bibliographystyle{ACM-Reference-Format}
\bibliography{Bibliography}



\end{document}